\documentclass{easychair}

\usepackage[utf8]{inputenc}
\usepackage[T1]{fontenc}
\usepackage{amsmath,amssymb,amsfonts}
\usepackage{graphicx}
\usepackage{booktabs}
\usepackage{placeins}
\usepackage{listings}
\usepackage{xcolor}
\usepackage{tikz}
\usetikzlibrary{positioning,arrows.meta,fit,backgrounds}
\usepackage[breakable]{tcolorbox}

\newtcolorbox{claudebox}[1][]{colback=white, colframe=black!45, boxrule=0.5pt, arc=0pt,
  left=5pt, right=5pt, top=4pt, bottom=4pt,
  before upper={\textwidth=\linewidth\sloppy}, #1}


\DeclareUnicodeCharacter{27E8}{\ensuremath{\langle}}
\DeclareUnicodeCharacter{27E9}{\ensuremath{\rangle}}

\newcommand{\ttt}[1]{\texttt{#1}}

\title{Symbolic Informalization of Lean's Mathlib\\ with Applications to Navier--Stokes and Riemann}
\titlerunning{Symbolic Informalization of Lean's Mathlib}

\author{Aarne Ranta}
\authorrunning{Aarne Ranta}

\institute{
  Department of Computer Science and Engineering,\\
  Chalmers University of Technology and University of Gothenburg,\\
  email aarne.ranta@cse.gu.se
  }

\begin{document}

\maketitle

\subsection*{Abstract}

Symbolic informalization is rule-based translation from formal code to natural language and ordinary mathematical symbolism.
It enables human users of proof systems such as Lean and Rocq to understand formal proofs without having to read the code. 
It can, in particular, help assess whether anything has got ``lost in translation'' in AI-generated formal proofs.

This paper builds on the system Informath, which provides symbolic informalization for Agda, Lean, Rocq, and an increasing number of other systems, via the intermediate formalism Dedukti.
Informath has a grammar, written in GF (Grammatical Framework), that translates the logical structure of definitions, statements, and proofs.
Atomic predicates and functions can always be translated verbatim.
But to improve readability, the grammar can be extended with a translation lexicon that maps formal constants to natural language and/or \LaTeX\ expressions.
Lean's Mathlib has 40,959 defined constants at the time of writing.
The work reported in this paper includes a lexicon that covers 29,193 (71\%) of Mathlib constants and 90\% of their occurrences in the informalized code.

The lexicon is built with the help of Claude Code (Opus 5.5).
It uses Mathlib's docstrings, the constant symbols themselves, and a base vocabulary of mathematical terms, to generate entries in the translation lexicon.
Each entry is checked with Informath software to guarantee grammaticality and basic semantic well-typedness.
Precise semantic correctness must be left for humans to assess, but checking a finite set of rules at compile time is a more manageable task than checking each output at runtime.

As case studies, the Navier--Stokes proof from OpenAI and the Riemann hypothesis proof from Anthropic are informalized.
In the resulting texts, every word and symbol can be traced exactly to the formal code.

The Informath system, the lexicon, and the generated texts are available via a web page linked to Mathlib and also as a stand-alone program applicable to arbitrary Lean code.
Informath can also be used via Visual Studio Code and other editors for Lean.
The system works for several languages, at the time of writing for Czech, English, French, German, and Swedish, as well as formal logic with \LaTeX\ symbols.
The lexicon can also be used independently of Informath for documentation and template-based informalization.

{\sloppy\noindent
\textbf{Keywords:} autoformalization, informalization, Grammatical Framework, Lean, Mathlib, Navier--Stokes, Riemann hypothesis\par}

\begin{claudebox}
  \textbf{AI usage.}
  Figures and tables enclosed in frames like this have been partly or entirely created by Claude Code (Opus 5.5).
  All other text is the author's own. But it has been proof-read by Claude, which has resulted in some local corrections.
\end{claudebox}

\section{Introduction}
\label{sec:intro}

Formal proof systems such as Agda \cite{norell-2007}, Lean \cite{demoura-al-2015}, and Rocq \cite{bertot-casteran-2004} have algorithms that can check all proofs written in them.
Combined with large language models (LLMs), they enable the construction of AI systems that can solve mathematical problems in a formally verifiable way.
In such an AI system, an LLM suggests proofs or proof steps written in formal code, while the proof system checks their correctness and gives feedback to the LLM in a reinforcement learning loop until a correct proof is reached.
The development of such systems has accelerated in the past year, ranging from the formalization of a topology textbook \cite{urban-2026} to a solution of a Navier--Stokes problem \cite{navier-2026} and of the Riemann hypothesis \cite{alpoge-2026}.

A problem that remains is the relation of the formal code to the original text or problem statement.
Does the formal code really say the same thing as the text?
Did the LLM understand the problem properly, or did it solve a different problem?
This question has been raised in suggestions that some content can get ``lost in translation'' \cite{bastounis-al-2026}.

The usual way to assess the correspondence is human inspection of the code.
As argued in \cite{bastounis-al-2026}, such inspection can \textit{only}\ be carried out by a human, because the meaning of natural language text is not mechanically decidable and is therefore a radically uncomputable problem.
The comparison can be an intimidating task, because of the complexity and the sheer size of the code.
For instance, in the Navier--Stokes case, the informal text is 166 pages and the Lean code is 641,000 lines.
What is more, the Lean code relies on Mathlib \cite{mathlib-2020}, which consists of over 200,000 theorems and definitions and 2.4 million lines of code.
An LLM can, of course, itself produce a back-translation of formal code to informal language \cite{jiang-al-2024}.
However, since there is no automatic way to check the result, the problem of correspondence between the formal and the informal remains.

A possible solution is \textbf{symbolic informalization}: the translation of code by formal rules \cite{coscoy-al-1995,wang-al-2018,ranta-2026b}.
Such rules are similar to the rules that check proofs in the formal proof system: they are recursive functions that traverse the syntax tree of the code.
They can hence be made \textbf{correct by construction}, in the sense that the set of rules is finite, and one can become convinced of its correctness by inspecting the rules one by one, possibly aided by automatic checks of aspects such as grammatical correctness and preservation of information.
In the long run, writing these rules is more productive than manually inspecting the output of informalization --- just like writing a proof checker is more productive than manually inspecting proofs one by one.

Correct by construction does not mean \textit{infallible}, because rule systems can have bugs, just like any piece of software (including proof checkers).
But the point is that these bugs can be identified and fixed, which gradually makes the system more reliable.
In this respect, symbolic informalization is similar to formal proof checking and fundamentally different from guesses made by an LLM.

A problem with symbolic informalization, just like with symbolic methods in general, is that it is laborious and hard to scale \cite{jiang-al-2024}.
This problem is evident in cases that have the size of Mathlib, Navier--Stokes, and Riemann.
In this paper, we approach the problem by building on the system Informath \cite{ranta-2026b}, which is already capable of translating any Lean code and can be extended with a lexicon that takes care of the constants introduced in any theory written in Lean.
Building such a lexicon for Lean's Mathlib enables us to address any project using Mathlib, including the Navier--Stokes proof from OpenAI and the Riemann hypothesis proof by Levent Alpöge at Anthropic.

A major part of the lexicon is implemented by agentic coding with an LLM, Claude Opus 5.5.
The result is a set of over 29,000 translation rules extracted from docstrings, identifier names, and Informath's base vocabulary of mathematical words.
The problem of checking the informalization is thereby reduced to checking these rules --- which is a considerable task, but a finite one.

At the time of writing, most of the rules remain to be checked by humans, but they have already been checked for grammatical soundness and type-correctness, and largely for the preservation of information, a \textbf{round-trip property} (Table~\ref{tab:roundtrip}).
Even in an unchecked form, informalization with these new rules gives a more readable document than the formal code itself, at least to readers who are not familiar with Lean and Mathlib.

The structure of the paper is as follows:
Section~\ref{sec:informath} gives a brief summary of Informath and the kinds of rules that it contains.
Section~\ref{sec:agentic} explains the interaction with a coding agent (Claude Code) when extending Informath rules.
Section~\ref{sec:mathlib} summarizes the current status of informalizing Lean's Mathlib.
Section~\ref{sec:navier} describes the case studies with Navier--Stokes and Riemann.
Section~\ref{sec:other} lists some other uses of the work.
Section~\ref{sec:evaluation} gives a preliminary evaluation in terms of effort, confidence, and semantic faithfulness.
Section~\ref{sec:conclusion} concludes.

\section{Informath}
\label{sec:informath}

\begin{figure}[tbp]
\centering
\includegraphics[width=0.98\textwidth]{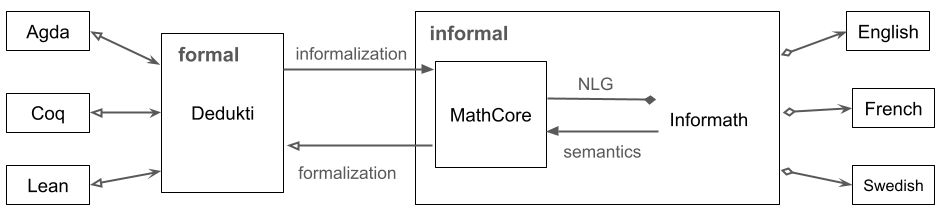}
\caption{The architecture of Informath.
  The figure uses hollow arrowheads to express partiality and diamond arrowheads to express the possibility of multiple results. NLG means Natural Language Generation: the generation of alternative expressions for a given meaning.
}
\label{fig:informath}
\end{figure}

Informath \cite{ranta-2024,ranta-2026b} is an executable program and a software library for converting mathematical content between different systems and languages, as shown in Figure~\ref{fig:informath}.
Its core is a two-way mapping between Dedukti \cite{assaf-al-2023} and GF (Grammatical Framework) \cite{ranta-2004,ranta-2011}.
Dedukti is a logical framework designed to function as a hub between proof systems, including Agda, Lean, and Rocq.
GF is a grammar formalism built on top of a logical framework.
The grammar consists of linearization rules that convert formulas in the logical framework (seen as \textbf{abstract syntax trees}) to strings in different languages.

The \textbf{resource grammar library} (RGL) of GF implements rules for surface syntax and morphology, taking care of the grammatical correctness of applications that use the library \cite{ranta-2009,ranta-2009b,ranta-al-2020}.
The RGL is an integral part of GF in the same way as Mathlib is a part of Lean, and it is available for over 40 languages.
It is an essential asset for Informath, enabling it to generate fluent and grammatically correct informal language and saving months of grammar writing work.
It also enables the extraction of complex rules from simple examples, especially when building the translation lexicon.

The front-end and back-end languages in Figure~\ref{fig:informath} are just a sample: due to its interlingual structure, Informath can translate between any formalisms that have mappings to Dedukti and any natural language definable in GF.
But the interlingual structure also means that we can here focus on one formalism (Lean) and one natural language (English) \textit{without loss of generality}.

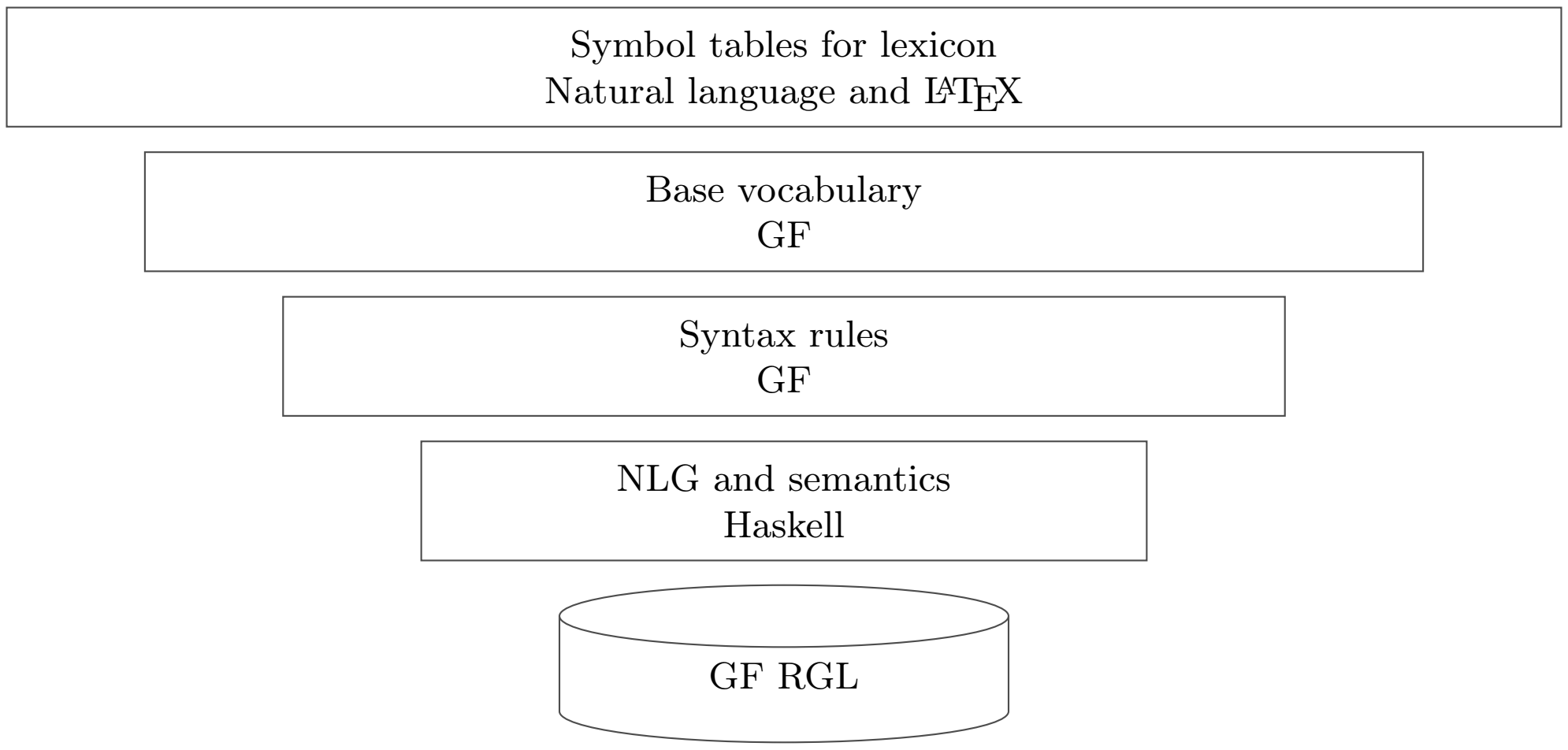
\begin{figure}[tbp]
\centering
\begin{tikzpicture}[
    layer/.style={draw=black!70, align=center, font=\small, minimum height=10mm, inner sep=2pt},
    every node/.append style={text depth=0pt}]
  \node[layer, minimum width=0.90\textwidth] (sym) at (0, 0)
    {Symbol tables for lexicon\\Natural language and \LaTeX};
  \node[layer, minimum width=0.74\textwidth, below=2mm of sym] (lex)
    {Base vocabulary\\GF};
  \node[layer, minimum width=0.58\textwidth, below=2mm of lex] (syn)
    {Syntax rules\\GF};
  \node[layer, minimum width=0.42\textwidth, below=2mm of syn] (nlg)
    {NLG and semantics\\Haskell};
  \def\rw{0.13\textwidth}\def\rh{2.6mm}\def\rd{8mm}
  \path (nlg.south) ++(0, -2mm - \rh) coordinate (top);
  \draw[draw=black!70]
    (top) ++(-\rw, 0) -- ++(0, -\rd)
    arc[start angle=180, end angle=360, x radius=\rw, y radius=\rh]
    -- ++(0, \rd);
  \draw[draw=black!70] (top) ellipse[x radius=\rw, y radius=\rh];
  \path (top) ++(0, -\rd/2 - 1mm) node[font=\small] {GF RGL};
\end{tikzpicture}
\caption{The Informath deployment stack: types of rules and their implementation languages.}
\label{fig:stack}
\end{figure}

The rules of Informath belong to several levels, as shown in Figure~\ref{fig:stack}.
The top level, \textbf{symbol table}, can be built by just editing a text file, which is read at runtime without the need to recompile the system.
It is the translation lexicon that defines the mappings between formal constants and natural language expressions and/or \LaTeX\ macros.
To give an example, Mathlib defines modular equality as a three-place predicate of natural numbers:
\begin{lstlisting}
def Nat.ModEq (n a b : ℕ) :=
  a % n = b % n
\end{lstlisting}
Its symbol table entry gives a verbal and a symbolic rendering as follows:
\begin{lstlisting}
Nat__ModEq : "#2 is congruent to #3 modulo #1" | $#2 \equiv #3 \pmod{#1}$
\end{lstlisting}
This format is designed to be both intuitive for users to write manually and easy enough for LLMs to produce.
The verbal rendering is parsed by the Informath grammar into a two-place adjective (\textit{congruent to}) with an additional argument (\textit{modulo} $n$); the numbered arguments \verb|#1|, \verb|#2|, \verb|#3| permute the arguments of the Lean constant, so that the modulus comes last in the informal sentence although it comes first in Lean.
The resulting reading is, for example, \textit{$41$ is congruent to $13$ modulo $7$} (verbal reading) or $41 \equiv 13 \pmod{7}$ (symbolic reading).
Both the symbolic and the verbal reading can be produced by Informath, but the symbolic reading is usually preferred if all arguments of the function have symbolic readings; otherwise, a verbal reading must be used.

Notice that the symbol table entry looks like a template (similar to context-free grammar rules or mixfix declarations).
Therefore it can also be used as a component in template-based natural language generation.
But in the context of GF, it does more: parsing it by the Informath grammar makes it into a grammatical function that can be used in different combinations.
Examples in English are plural subjects requiring \textit{are} instead of \textit{is} (\textit{all elements of set} $A$ \textit{are congruent to\ldots}) and post-modifiers without any verb (\textit{every number congruent to\ldots}).
In many other languages, the impact of the grammar is even larger, because the adjective may need to be inflected in gender and number, and the arguments may require different cases.
For those languages, pure template-based generation is unlikely to produce grammatically correct output at all.

The second level, \textbf{base vocabulary}, contains words that can be used in symbol tables, together with their grammatical properties expressed in GF code.
Thus each word is equipped with its part of speech and relevant inflection forms, such as adjective (e.g.\ \textit{congruent}, with no inflection forms in English), noun (e.g.\ \textit{radius}, with plural \textit{radii}), and verb (e.g.\ \textit{multiply}, with third-person present \textit{multiplies}).
In languages other than English, the required information is much richer, but it can usually be inferred from the basic form by the RGL. 
If the base vocabulary is extended, the GF grammar must be recompiled to make the new words available.
Prior to the Mathlib experiment, the base vocabulary had 3,800 words, to which Mathlib added 714.

The third level, \textbf{syntax rules}, defines expressions for definitions, statements, and proofs on the structural level.
Since Informath already has complete coverage of Dedukti, there is never a strict need to write such rules.
But extensions can be desirable if one wants to match the style of a given source text.
This happens, in particular, when the task is to autoformalize a text and produce an informalization that is as close to the original text as possible.
Informath has the ambition to approximate ordinary mathematical language, as described in \cite{ganesalingam-2013}.
In the Mathlib experiment, however, the starting point was Lean code with very few clues suggesting new syntax.
The only exceptions were tactic-based proofs and algebraic structures, which have no direct counterparts in Dedukti.
In addition, the docstrings and ocular inspection of the results suggested some more rules to improve fluency.

The fourth level, \textbf{NLG and semantics}, maps between Dedukti code and Informath's abstract syntax trees (NLG = Natural Language Generation).
The mappings are written in Haskell and need to be extended whenever a new syntax rule is added to the grammar.
The translation goes via a fragment of the grammar called \textbf{MathCore}, with direct translations from Dedukti and back, using natural language words and syntax.
In semantics, any new syntactic structure must be converted to MathCore.
This practice follows the natural language semantics tradition of Montague \cite{montague-1974}, where every syntactic rule is equipped with a semantic rule.
In NLG, new syntax rules can be added as alternatives to MathCore, and they are expected to obey the semantics defined for them.
In other words, NLG and semantics are related by the \textbf{round-trip condition}: if a Dedukti judgement is translatable to an Informath tree, then this tree has the original judgement among the judgements returned by semantics. 
Notice the plural ``judgements'' here: Informath, like ordinary mathematical language, can be syntactically ambiguous \cite{ganesalingam-2013}.
In carefully written mathematical text, the ambiguity can always be resolved by semantic checking; if not, Informath can give warnings and reject ambiguous NLG results.

The fifth level, \textbf{GF Resource Grammar Library}, is taken for granted in Informath.
Its users are thereby freed from thinking about syntactic structure, word order, and inflection, even in languages where those rules are much more complex than in English.
Nevertheless, in the course of the project, we have experimented with using an LLM to complete the RGL for languages where it was not yet sufficient for the needs of Informath; see Section~\ref{sec:agentic}.

Informath \textit{without} a symbol table and syntax extensions is already sufficient for informalizing Lean and therefore Mathlib.
When used in this way, most Mathlib constants are rendered verbatim, similarly to Verbose Lean \cite{massot-2024} and an older informalization system for Rocq (then Coq) \cite{coscoy-al-1995}.
But the readability of such translations becomes low when applied to complex mathematical content, and it requires the reader to know what mathematical concepts are denoted by each formal constant.
Therefore, the most important task when applying Informath to new formal code is to write a symbol table that maps the new constants to informal expressions.
Any future Lean code that uses only the constants defined in Mathlib and equipped with symbol table entries can be informalized without any new Informath rules.

\section{Agentic coding of Informath rules}
\label{sec:agentic}

Based on earlier GF work on the language of mathematics, in particular \cite{hallgren-ranta-2000,saludes-xambo-2011,caprotti-saludes-2012,ranta-2011c,pathak-2024}, Informath started in 2024 as a traditional programming project with hand-written Haskell and GF code extended in \cite{ranta-2024} with grammar-based lexicon extraction.
A full-scale translator with all the functionalities shown in Figure~\ref{fig:informath} was ready in summer 2025 and reported in \cite{ranta-2026b}.   
Experiments on using LLMs to generate Informath code started in June 2026.

The first targets were proof texts, which had been treated only superficially in the first versions of Informath --- basically, with a straightforward rendering of Dedukti's proof objects built by abstractions and applications.
The resulting texts were too verbose, poorly structured, and therefore hardly readable.
The first step toward more readable proofs was to convert tree-like proof objects to linear sequences of proof steps, generalizing an algorithm for natural deduction \cite{vonplato-2017} to Dedukti.
We started with a quick implementation that had some known bugs and asked Claude Code to analyze the code and fix the bugs.
As this went well, we later asked Claude to help with new ideas, such as proof aggregation inspired by \cite{coscoy-al-1995} and tactic proofs inspired by \cite{massot-2024}.
An example of both proof styles is shown in Figure~\ref{fig:proofs}.

The second experiment with Claude Code was to port the Informath grammar to new languages: Finnish, Czech, and Polish.
Due to the high-level implementation of the grammar using the GF RGL, this was a smooth task, even though Czech and Polish required some work --- also carried out by Claude --- on the RGL itself.
The results are documented on the Informath GitHub\footnote{\url{https://github.com/GrammaticalFramework/informath/tree/main/doc/vibe}}.
Although not yet included in the ``official'' grammar of Informath, they show that Claude Code is good at generating the relatively unknown GF language and also at reasoning about linguistic details such as word inflection.
The informalization of Mathlib could therefore be extended to a multilingual document.

\begin{figure}[tbp]
\begin{claudebox}
\centering
\begin{tikzpicture}[
    node distance=6mm and 4mm,
    src/.style={draw=black!60, fill=yellow!15, rounded corners=1pt, align=center, font=\footnotesize, minimum height=9mm},
    prog/.style={draw=blue!60, fill=blue!8, rounded corners=4pt, align=center, font=\footnotesize, minimum height=9mm},
    file/.style={draw=black!50, fill=white, align=center, font=\footnotesize, minimum height=9mm},
    outp/.style={draw=green!50!black, fill=green!8, rounded corners=1pt, align=center, font=\footnotesize, minimum height=9mm},
    arr/.style={-{Stealth[length=2mm]}, thick, black!70},
    ]
  \node[src]  (lean)   {Lean code\\(using Mathlib)};
  \node[prog, right=of lean]  (export) {Lean elaborator\\+ \ttt{Export.lean}};
  \node[file, right=of export] (dk)  {Dedukti\\(\ttt{.dk})\\+ \ttt{\#HIDE} table};
  \node[prog, right=of dk]  (run)  {RunInformath\\(GF grammar)};
  \node[outp, right=of run]  (text) {English, French,\\formulas\\(text, HTML, PDF)};
  \node[src, above=of run] (tables) {symbol tables\\(\ttt{.dkgf})};
  \node[prog, left=13mm of tables] (agent) {coding agent\\(Claude Code)};
  \node[src, left=6mm of agent] (docs) {docstrings, names,\\informal sources};
  \draw[arr] (lean) -- (export);
  \draw[arr] (export) -- (dk);
  \draw[arr] (dk) -- (run);
  \draw[arr] (run) -- (text);
  \draw[arr] (tables) -- (run);
  \draw[arr] (agent) -- node[above, font=\scriptsize] {proposes} (tables);
  \draw[arr] (docs) -- (agent);
  \draw[arr, dashed] (run.north east) to[bend right=40] node[pos=0.85, above right, font=\scriptsize] {grammar check} (tables.east);
  \draw[arr, dashed] (text.north) to[out=110, in=20] node[above, font=\scriptsize] {feedback} (agent.north east);
\end{tikzpicture}
\caption{From Lean code to informalized text. The coding agent proposes symbol table entries, which are checked by the grammar before they are used; the resulting texts give further feedback to the agent.}
\label{fig:flow}
\end{claudebox}
\end{figure}
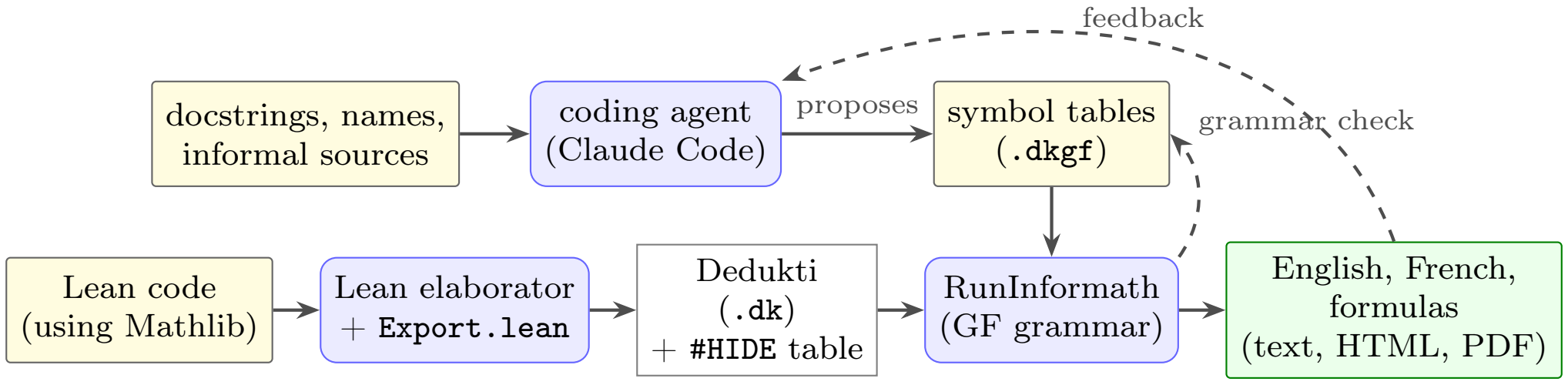

The process of informalizing Lean (or any other formalism) with agentic coding is shown in Figure~\ref{fig:flow}.
Like agentic autoformalization \cite{urban-2026}, the process includes a feedback loop between the LLM and symbolic checking.
In Figure~\ref{fig:flow}, the main feedback comes from RunInformath, which is the executable program of Informath.
Its main task is informalization (converting Dedukti code to GF syntax trees, performing NLG optimizations, and linearizing the results).
But it also has a parser and type checker for symbol table entries, deciding their grammatical correctness and semantic well-typedness (e.g.\ arity).
It ensures that informalization does not crash at runtime, which it could do if the symbol table was ill-formed.

Another feedback loop in Figure~\ref{fig:flow} comes from the generated texts.
Here, the LLM's general knowledge of natural language is exploited in judging the fluency of the text.
How this works internally is less easy to explain than RunInformath's rule-based feedback.
However, since its output is checked again by RunInformath, we can trust that it does not destroy grammatical correctness and semantic adequacy.

From Figure~\ref{fig:flow} together with Figure~\ref{fig:informath}, one can read the possible sources of error in the informalization of a piece of Lean code:
\begin{itemize}
\item Conversion from Lean to Dedukti: this is a Claude-generated Lean script and not yet completely checked.
  It is simpler than the full-scale Lean to Dedukti converter of \cite{vaishnav-2026}, omitting information that is not relevant for informalization.
  \item Symbol tables mapping Lean concepts to informal expressions: mostly Claude-generated and in crucial need of human checking.
  \item Conversion from Dedukti to Informath: Haskell code, most of which belongs to the original hand-written Informath, with some Claude-generated extensions. 
  \item Choice of NLG variant: mostly hand-written Haskell code from the original Informath generating variants, a fluency ranking function based on factors such as tree depth and string length, and LLM-based fluency decisions.
    As long as all the variants are semantically faithful to the formal code, only the fluency decision can go wrong.
  \item Linearization: GF rules based on the RGL.
    Errors can result from wrong choices of RGL functions and --- especially for those languages whose RGL is partly Claude-generated --- from errors in the RGL. 
\end{itemize}
The most substantial source of errors is clearly the symbol table.
Even if its grammatical correctness and semantic adequacy are checked, the actual match between formal concepts and their verbalizations can only be judged by humans.
This is a task that \cite{bastounis-al-2026} classify as SCI($\infty$), ``harder than any computational problem''.
The practical consequence is that the formalization of an informal proof can prove a statement different from the original, because the statement is misunderstood.
In our informalization of Lean's Mathlib, we have already seen risky constructions produced by naïvely following the original documentation.
For example, the documentation of Mathlib uses the expression ``square root'' for many constants of the form \texttt{X.sqrt}, where \texttt{X} can be real, complex, rational, or integer.
A statement informalized as ``the square root of $2$ is rational'' can therefore be proved in Lean, if the symbol table blindly follows the documentation.

The other sources of errors are more manageable in the sense that the code corresponding to them is more limited.
At the same time, they need more expertise to check and fix, because they are more complicated.
To give an idea of the size and proportion of these components, Table~\ref{tab:claude} shows the Claude contributions to the most critical Haskell and GF modules.

\begin{table}[tbp]
\begin{claudebox}
\centering\scriptsize
\begin{tabular}[t]{lrrr}
\toprule
\multicolumn{4}{l}{\textbf{Haskell, \ttt{src/*.hs}}} \\
module & Claude & other & Claude \% \\
\midrule
\texttt{AnnotateDedukti} & 325 & 133 & 71 \\
\texttt{BuildConstantTable} & 139 & 265 & 34 \\
\texttt{Dedukti2MathCore} & 146 & 337 & 30 \\
\texttt{DeduktiOperations} & 62 & 311 & 17 \\
\texttt{DeduktiTheoryAPI} & 8 & 68 & 11 \\
\texttt{Environment} & 0 & 65 & 0 \\
\texttt{Informath2MathCore} & 226 & 225 & 50 \\
\texttt{MathCore2Dedukti} & 82 & 338 & 20 \\
\texttt{MathCore2Informath} & 726 & 283 & 72 \\
\texttt{NLGCheck} & 306 & 0 & 100 \\
\texttt{ProofText} & 659 & 115 & 85 \\
\texttt{Ranking} & 68 & 50 & 58 \\
\texttt{Semantics} & 5 & 116 & 4 \\
\texttt{SpecialConstants} & 5 & 44 & 10 \\
\texttt{Utils} & 36 & 100 & 26 \\
\bottomrule
\end{tabular}
\quad
\begin{tabular}[t]{lrrr}
\toprule
\multicolumn{4}{l}{\textbf{GF abstract syntax and functors, \ttt{grammars/*.gf}}} \\
module & Claude & other & Claude \% \\
\midrule
\texttt{Categories} & 2 & 59 & 3 \\
\texttt{CategoriesFunctor} & 13 & 101 & 11 \\
\texttt{Examples} & 7 & 98 & 7 \\
\texttt{ExamplesFunctor} & 15 & 110 & 12 \\
\texttt{Identifiers} & 0 & 9 & 0 \\
\texttt{Informath} & 0 & 12 & 0 \\
\texttt{MathCore} & 3 & 91 & 3 \\
\texttt{MathCoreFunctor} & 42 & 136 & 24 \\
\texttt{MathExtensions} & 35 & 78 & 31 \\
\texttt{MathExtensionsFunctor} & 86 & 100 & 46 \\
\texttt{Mathlib} & 716 & 0 & 100 \\
\texttt{NaturalDeduction} & 0 & 25 & 0 \\
\texttt{ProofUnits} & 21 & 35 & 38 \\
\texttt{ProperNames} & 0 & 374 & 0 \\
\texttt{ProperNamesFunctor} & 0 & 375 & 0 \\
\texttt{SymbolicConstants} & 1 & 59 & 2 \\
\texttt{Terms} & 16 & 47 & 25 \\
\texttt{UserExtensions} & 8 & 10 & 44 \\
\texttt{VerbalConstants} & 0 & 87 & 0 \\
\texttt{WikidataWords} & 0 & 2020 & 0 \\
\bottomrule
\end{tabular}
\caption{Claude-generated Haskell and GF code in Informath: the number of non-empty lines that are not comments by Claude and by others, and the share of Claude's lines, per module.
  A line is counted as Claude's if \ttt{git blame} attributes it to a commit co-authored by Claude (306 of the 1,198 commits, since July 2026).
  The GF code includes abstract syntaxes and functors (\ttt{incomplete concrete}, language-independent concrete syntax modules that use the RGL API), counted in the same way; the language-specific concrete syntaxes are not counted. For English specifically, Claude-generated code appears only in \texttt{MathlibEng}, which contains the extra words needed in \texttt{Mathlib}. For other languages, the proportion of Claude's code is higher.
}
\label{tab:claude}
\end{claudebox}
\end{table}

\section{Informalizing Mathlib}
\label{sec:mathlib}

The informalization of Mathlib is produced by a script that works for any Lean code.
It combines the \texttt{Export.lean} program with a call to \texttt{RunInformath} (cf.\ Figure~\ref{fig:flow}).
It is available in a public Git repository\footnote{\url{https://github.com/GrammaticalFramework/mathlib-informath}}, which contains the reusable code, the resulting symbol table and informalizations from a snapshot of Mathlib\footnote{\url{https://github.com/leanprover-community/mathlib4} from 2026-11-16}, and the case studies on Navier--Stokes and Riemann.
The statistics shown in this paper are computed from mathlib4 15cf10d as informalized in mathlib-informath 5235811.

Mathlib, as informalized, consists of two main parts:
\begin{itemize}
\item Definitions: all definitions of mathematical concepts (excluding theorems with proofs).
\item Theorems: all theorems with their proofs belonging to a typical undergraduate curriculum.
\end{itemize}
Table~\ref{tab:mathlib} shows statistics of both these parts.

\begin{table}[tbp]
\begin{claudebox}
\centering\footnotesize
\begin{tabular}{lrrrr}
\toprule
\multicolumn{5}{l}{\textbf{Definitions of all of Mathlib}} \\
\midrule
definitions & \multicolumn{4}{r}{40,959} \\
with a generated wording & \multicolumn{4}{r}{29,193 (71\%)} \\
\midrule
\multicolumn{5}{l}{\textbf{Statements and proofs of 82 modules}} \\
\midrule
& declarations & fully worded & theorems & with a proof text \\
\midrule
Order, algebra, structures, primes & 756 & 672 & 621 & 508 \\
Logic, sets, orders & 1,953 & 1,653 & 1,884 & 1,489 \\
Groups and rings & 2,277 & 1,687 & 2,017 & 1,881 \\
Elementary number theory & 893 & 741 & 847 & 834 \\
Finite sets and sums & 771 & 609 & 754 & 739 \\
Linear algebra, ideals, polyn. & 1,029 & 689 & 959 & 921 \\
Topology and analysis & 1,409 & 1,184 & 1,355 & 1,270 \\
\midrule
all & 9,088 & 7,235 (80\%) & 8,437 & 7,642 (91\%) \\
\bottomrule
\end{tabular}
\caption{Mathlib covered by Informath.
A statement is \textit{fully worded} if its English reading shows no raw Lean constants (bound variables do not count).
Languages other than English may have lower counts of fully worded statements, because of missing vocabulary.  
The 29,193 definitions with a wording include 1,981 entries revised by Claude from the docstrings and Lean types and checked by the grammar.
Of the 7,642 proof texts, 3,700 are from proof terms and 3,942 from tactic proofs, in 27,954 lines.}
\label{tab:mathlib}
\end{claudebox}
\end{table}

The rationale behind taking definitions separately was to cover all concepts that might be used in work that builds on Mathlib --- in particular, the Navier--Stokes and Riemann proofs.
Traversing the 40,959 definitions gave 29,193 of them a symbol table entry, which is 71\% of the total. 
Hence, work remains to be done to complete the Mathlib symbol table --- as well as checking the already included entries.
An example of the informalization of a definition is shown in Figure~\ref{fig:entry}.

\begin{figure}[tbp]
\begin{claudebox}
\centering
\begin{minipage}{0.96\textwidth}
\small
\textbf{Prime} \hfill \ttt{Mathlib/Algebra/Prime/Defs.lean}, line 41

\smallskip
\textit{Lean:}
\begin{lstlisting}[basicstyle=\ttfamily\footnotesize]
/-- An element `p` of a commutative monoid with zero (e.g., a ring) is called *prime*,
if it's not zero, not a unit, and `p ∣ a * b → p ∣ a ∨ p ∣ b` for all `a`, `b`. -/
def Prime (p : M) : Prop :=
  p ≠ 0 ∧ ¬IsUnit p ∧ ∀ a b, p ∣ a * b → p ∣ a ∨ p ∣ b
\end{lstlisting}

\textit{Dedukti:}
\begin{lstlisting}[basicstyle=\ttfamily\footnotesize]
def Prime : (M : Set) -> (p : Elem M) -> Prop :=
  M => p => and (Neq p 0) (and (not (IsUnit M p)) (forall M (a => forall M (b =>
    if (divide p (times a b)) (or (divide p a) (divide p b)))))).
\end{lstlisting}

\textit{English:}
Let $M$ be a set. Let $p \in M$. Then $p$ is prime, if all of the following hold:
\begin{itemize}\setlength{\itemsep}{0pt}\setlength{\parskip}{0pt}
\item $p \neq 0$.
\item $p$ is not a unit.
\item for all elements $a$ and $b$ of $M$, if $p$ divides $a \times b$, then $p$ divides $a$ or $p$ divides $b$.
\end{itemize}

\smallskip
\textit{French:}
Soit $M$ un ensemble. Soit $p \in M$. Alors $p$ est premier si toutes les conditions suivantes sont satisfaites :
\begin{itemize}\setlength{\itemsep}{0pt}\setlength{\parskip}{0pt}
\item $p \neq 0$.
\item $p$ n'est pas une unité.
\item pour tous les éléments $a$ et $b$ de $M$, si $p$ divise $a \times b$, alors $p$ divise $a$ ou $p$ divise $b$.
\end{itemize}

\smallskip
\textit{Formula:}
$M \in \mathrm{Set}, p \in M \vdash \mathrm{Prime} (p) :\Leftrightarrow p \neq 0 \wedge (\neg \mathrm{IsUnit} (p) \wedge (\forall a \in M . \forall b \in M . p \mid a \times b \rightarrow p \mid a \vee p \mid b))$
\end{minipage}
\caption{An entry for a definition in \ttt{mathlib-informath.html}.
The symbol table entries used are \ttt{Prime : "\#1 is prime"} and \ttt{IsUnit : "\#1 is a unit"}; the implicit argument $M$ of the Lean definition is an explicit argument in Dedukti, and a conjunction of three or more conditions is read as a list; \ttt{divide}, \ttt{times}, \ttt{Neq}, and the logical constants are Informath's base constants, to which Lean's \ttt{Dvd.dvd}, \ttt{HMul.hMul}, \ttt{Ne} etc.\ are mapped.}
\label{fig:entry}
\end{claudebox}
\end{figure}

The theorems part includes 8,437 theorem statements with 7,642 proofs, covering Mathlib directories on logic, set theory, number theory, algebra, analysis, and topology.
An example theorem and its proof --- in both proof object and tactic format --- are shown in Figure~\ref{fig:proofs}.

\begin{figure}[tbp]
\begin{claudebox}
\centering\footnotesize
\begin{tabular}{p{0.46\textwidth}|p{0.46\textwidth}}
\textbf{Tactic proof} & \textbf{Proof object} \\
\midrule
\begin{lstlisting}[basicstyle=\ttfamily\scriptsize,xleftmargin=0mm]
theorem dvd_trans_tactic {a b c : ℕ}
    (h1 : a ∣ b) (h2 : b ∣ c) : a ∣ c := by
  obtain ⟨k, hk⟩ := h1
  obtain ⟨l, hl⟩ := h2
  refine ⟨k * l, ?_⟩
  rw [hl, hk, mul_assoc]
\end{lstlisting}
&
\begin{lstlisting}[basicstyle=\ttfamily\scriptsize,xleftmargin=0mm]
theorem dvd_trans_term {a b c : ℕ}
    (h1 : a ∣ b) (h2 : b ∣ c) : a ∣ c :=
  Exists.elim h1 (fun k hk =>
    Exists.elim h2 (fun l hl =>
      ⟨k * l, Eq.trans hl (Eq.trans
        (congrArg (· * l) hk)
        (mul_assoc a k l))⟩))
\end{lstlisting}
\\
\midrule
\multicolumn{2}{p{0.94\textwidth}}{\textit{Statement, both:}
Let $a, b, c \in \mathbb{N}$ such that $a \mid b$ and $b \mid c$. Then $a \mid c$.} \\
\midrule
\begin{tabular}[t]{@{}r@{~}p{0.40\textwidth}@{}}
1. & Let $k \in \mathbb{N}$ such that $b = a \times k$. \hfill \ttt{[obtain ⟨k, hk⟩ := h1]} \\
2. & Let $l \in \mathbb{N}$ such that $c = b \times l$. \hfill \ttt{[obtain ⟨l, hl⟩ := h2]} \\
3. & It is enough to show that $c = a \times (k \times l)$. \hfill \ttt{[refine ⟨k * l, ?\_⟩]} \\
4. & By rewriting, $c = a \times (k \times l)$. \hfill \ttt{[rw [hl, hk, mul\_assoc]]}
\end{tabular}
&
\begin{tabular}[t]{@{}r@{~}p{0.40\textwidth}@{}}
1. & Assume that both $a \mid b$ and $b \mid c$. \\
2. & \quad Let $k \in \mathbb{N}$ such that $b = a \times k$. \\
3. & \quad\quad Let $l \in \mathbb{N}$ such that $c = b \times l$. \\
4. & \quad\quad $b \times l = a \times k \times l$. \hfill \ttt{[congrArg 2]} \\
5. & \quad\quad $a \times k \times l = a \times (k \times l)$. \hfill \ttt{[mul\_assoc]} \\
6. & \quad\quad $b \times l = a \times (k \times l)$. \hfill \ttt{[Eq.trans 4, 5]} \\
7. & \quad\quad $c = a \times (k \times l)$. \hfill \ttt{[Eq.trans 3, 6]} \\
8. & \quad\quad There exists an element $c_1$ of $\mathbb{N}$, such that $c = a \times c_1$. \hfill \ttt{[existsI 7]} \\
9. & \quad $a \mid c$. \hfill \ttt{[existsE 1, 3, 8 (3)]} \\
10. & $a \mid c$. \hfill \ttt{[existsE 1, 2, 9 (2)]}
\end{tabular}
\end{tabular}
\caption{A Lean proof with tactics and as a proof object, and their Informath versions.
The tactic proof is read from the goals before and after each tactic, the proof object from its natural deduction structure.
The margins show the tactic or rule that justifies each line; in the proof object, the numbers refer to the lines used, and those in parentheses to the assumptions discharged.}
\label{fig:proofs}
\end{claudebox}
\end{figure}

The conversion rules implemented in our \texttt{Export.lean} script are summarized in Table~\ref{tab:lean2dedukti}.
It operates judgement by judgement, deciding whether to treat each as an axiom, a theorem with a proof, or a definition.
The exact format depends on the type of constant introduced in the judgement.
The distinctions needed in fluent informalization are finer than in the basic type theory of Dedukti \cite[Section 6]{ranta-2026b}.
The conversion must, among other things, preserve the distinction between propositions (sentences in natural language) and sets (common noun phrases).
These distinctions must also be obeyed by the symbol table entries, which is verified by Informath when the tables are built.

The conversion also tries to match the trusted, manually written symbol tables of basic Informath.
They cover logical constants, natural deduction rules, and basic arithmetic and set-theoretic operations.
In addition, the conversion uses special symbol table directives to hide coercions and implicit arguments that are typically omitted in informal language and can be restored by type checking.
\begin{table}
\begin{claudebox}%

\centering\footnotesize
\begin{tabular}{lll}
\toprule
& Lean & Dedukti \\
\midrule
type variable & $(\alpha : \ttt{Type}\ u)$ & \ttt{(X : Set)} \\
object & $(x : \alpha)$ & \ttt{(x : Elem X)} \\
hypothesis & $(h : P)$ & \ttt{(h : Proof P)} \\
class instance & \ttt{[Group G]} & \ttt{(\_ : Proof (Group G))} \\
function type & $\alpha \rightarrow \beta$ & \ttt{Elem X -> Elem Y} \\
quantifier in a proposition & $\forall x : \alpha,\ P$ & \ttt{forall X (x => P)} \\
implication in a proposition & $P \rightarrow Q$ & \ttt{if P Q} \\
equality of numbers & $a = b$ & \ttt{Eq a b} \\
equality of other objects & $a = b$ & \ttt{Eqt X a b} \\
mapped constant & $a \mid b$ & \ttt{divide a b} \\
other constant & \ttt{Finset.card s} & \ttt{Finset\_\_card X s} \\
\quad with a hidden argument & & \ttt{\#HIDE Finset\_\_card 1} \\
coercion & $\uparrow x$ & \ttt{Subtype\_\_val X P x} \\
\quad read as its argument & & \ttt{\#COERCION Subtype\_\_val 3} \\
bundled function, applied & \ttt{n.factorization p} & \ttt{Nat\_\_factorization\_\_app n p} \\
structure given explicitly & \ttt{IsOpen[f] s} & \ttt{IsOpen\_\_in X f s} \\
proof of an implication & $\lambda\, h \Rightarrow t$ & \ttt{ifI P Q (h => t)} \\
universe levels, found instances & & left out \\
\bottomrule
\end{tabular}
\caption{The main rules of the conversion from Lean to Dedukti.
  The lines \ttt{\#HIDE} and \ttt{\#COERCION} are generated with the Dedukti code and tell Informath which arguments not to show.
A class is exported both as a structure, for its definition, and as a predicate, for its uses.
A definition by cases or recursion is converted to Dedukti rewrite rules where possible, rather than by the recursors to which Lean compiles it.
A proof written as a term is translated to natural deduction.
A proof written with tactics is represented by a deep embedding as a sequence of steps.
The steps are a representation from which the text is generated, not a proof term that Dedukti could check.
}
\label{tab:lean2dedukti}
\end{claudebox}
\end{table}

While inspired by Vaishnav's full-scale Lean to Dedukti converter \texttt{lean2dk} \cite{vaishnav-2026}, Informath's \texttt{Export.lean} differs from it in several ways.
The differences are summarized in more detail in Table~\ref{tab:lean2dk}.
The main visible difference is the size of the generated Dedukti code.
Since \texttt{lean2dk} aims to produce code that type-checks in Dedukti, it must elaborate tactic-based proofs to proof terms.
In our translation, tactics are preserved and just encoded in Dedukti by deep embedding, as they are expected to produce more readable and certainly shorter text.

\begin{table}[tbp]
\begin{claudebox}
\centering\footnotesize
\begin{tabular}{p{0.21\textwidth}p{0.35\textwidth}p{0.35\textwidth}}
\toprule
& lean2dk & our converter \\
\midrule
purpose & checking, export to other systems & reading in natural language \\
types & codes in an encoding of Lean's type theory, \ttt{El l (Pi l1 l2 l3 A B)} & \ttt{Set}, \ttt{Elem}, \ttt{Prop}, \ttt{Proof} \\
universe levels & encoded, with rewrite rules computing their normal forms & left out \\
arguments of constants & all of them & instances left out, implicit ones marked as hidden \\
names & Lean's, for all constants & Informath's, for logic and arithmetic \\
computation & rewrite rules for definitions, recursors, projections, quotients & only the equations of definitions by cases, to be read \\
proofs & proof terms of all theorems, also those made by tactics & proof terms written by the author; tactic proofs as a deep embedding, a sequence of steps \\
result checked by & Dedukti, in a modified version & nothing; it must be readable by Informath \\
scope reported & lower-level modules of Lean's standard library \cite[Section 7.1]{vaishnav-2026} & all definitions of Mathlib; statements and proofs of 82 modules \\
\midrule
\ttt{Int.ofNat\_sub}: statement & 1,300 characters & 160 characters \\
\quad proof & 14,600 characters & 690 characters: 6 steps, not checkable as a proof \\
\bottomrule
\end{tabular}
\caption{Two conversions from Lean to Dedukti: lean2dk \cite{vaishnav-2026} and our \ttt{Export.lean}.
The main difference is in the purpose, implying that the results of our conversion do not necessarily type-check in Dedukti.
The example at the bottom is the theorem $\uparrow(n - m) = \uparrow n - \uparrow m$ in $\mathbb{Z}$ for natural numbers $m \leq n$.
In our converter, its statement is
\ttt{(m : Elem Nat) -> (n : Elem Nat) -> (h : Proof (Leq m n)) -> Proof (Eq (Nat\_\_cast Int (minus n m)) (minus (Nat\_\_cast Int n) (Nat\_\_cast Int m)))}.}
\label{tab:lean2dk}
\end{claudebox}
\end{table}

One could also compare Informath with Massot's Verbose Lean \cite{massot-2024}.
An example showing the differences can be found in Table~\ref{tab:verbose}.
Verbose Lean is designed for input: a student writes a proof in a controlled natural language, in which every sentence is a Lean tactic, and Lean checks it.
The language is simpler than Informath's: it mostly leaves the contents of statements in Lean's formal notation, even though a teacher can adapt it with notation rules, which are somewhat similar to Informath's symbol table entries.
The two can also be combined: Informath's grammar could be extended to cover Verbose Lean, so that Lean could check the informalized text.
In the other direction, Informath's symbol table entries could be converted into notation rules usable in Verbose Lean.

The controlled natural language of Verbose Lean is not expected to become a general input format for formal mathematics.
According to Massot, the goal of making formal code accessible to human readers is ``much more likely to be achieved by translating formalized mathematics to natural language a posteriori.
In particular such a translation can give access to information that was automatically inferred and to proofs that were automatically generated''
\cite[Section 7]{massot-2024}.
This is an excellent way to express what Informath aims to do.

\begin{table}[tbp]
\begin{claudebox}
\centering\footnotesize
\begin{tabular}{p{0.46\textwidth}|p{0.46\textwidth}}
\textbf{Verbose Lean}, written by a student & \textbf{Informath}, generated from Lean tactics \\
\midrule
Fix $\varepsilon > 0$ &
Let $\varepsilon \in \mathbb{R}$ such that $\varepsilon > 0$.
\hfill \ttt{[intro]} \\[1mm]
By hf applied to $\varepsilon$ using that $\varepsilon > 0$ we get $\delta$ such that
$\delta$\_pos : $\delta > 0$ and Hf : $\forall x,\ |x - x_0| \leq \delta \Rightarrow |f\,x - f\,x_0| \leq \varepsilon$ &
Let $\delta \in \mathbb{R}$ such that $\delta > 0$ and for all elements $x_2$ of $\mathbb{R}$, if $|x_2 - x_0| \leq \delta$, then $|f(x_2) - f(x_0)| \leq \varepsilon$.
\hfill \ttt{[rcases]} \\[1mm]
By hu applied to $\delta$ using that $\delta > 0$ we get $N$ such that Hu : $\forall n \geq N,\ |u\,n - x_0| \leq \delta$ &
Let $N \in \mathbb{N}$ such that for all $n \geq N$ in $\mathbb{N}$, $|u(n) - x_0| \leq \delta$.
\hfill \ttt{[rcases]} \\[1mm]
Let's prove that $N$ works : $\forall n \geq N,\ |f\,(u\,n) - f\,x_0| \leq \varepsilon$ &
It is enough to show that for all $n_1 \geq N$ in $\mathbb{N}$, $|f(u(n_1)) - f(x_0)| \leq \varepsilon$.
\hfill \ttt{[use]} \\[1mm]
Fix $n \geq N$ &
Let $n \in \mathbb{N}$ such that $n \geq N$.
\hfill \ttt{[intro]} \\[1mm]
By Hf applied to $u\,n$ it suffices to prove $|u\,n - x_0| \leq \delta$ \newline
We conclude by Hu applied to $n$ using that $n \geq N$ &
$|f(u(n)) - f(x_0)| \leq \varepsilon$.
\hfill \ttt{[exact]} \\
\end{tabular}
\caption{An example comparing Verbose Lean with Informath: a proof that continuity implies sequential continuity.
Left: the first example of \cite{massot-2024}, without its optional first line, which unfolds the definition of convergence.
Right: Informath's text for the plain Lean proof of the same theorem, with the names of the tactics.
}
\label{tab:verbose}
\end{claudebox}
\end{table}

\section{Informalizing Navier--Stokes and Riemann}
\label{sec:navier}

The Navier--Stokes experiment refers to the code published by OpenAI on 8 September 2026 under the title ``Finite-time Blowup for Navier--Stokes''\footnote{\url{https://github.com/openai/NavierStokesAndEuler} at f9e8bc5}.
It was proposed to solve one of the so-called Millennium problems declared by the Clay Mathematics Institute.
The solution was published as a 166-page paper and 641,000 lines of Lean code, both produced by an internal OpenAI model.

While the formal correctness of the proof was checked by Lean, its correspondence with the informal paper was challenged by authors who inspected the code, pointing out details ``lost in translation'' \cite{bastounis-al-2026}.
Without taking a position in this debate, we saw it as an opportunity to test the capability of Informath to scale up to Lean code of this size, helped by Claude (Opus 5.5).
The resulting code is in the mathlib-informath repository\footnote{\url{https://github.com/GrammaticalFramework/mathlib-informath/tree/main/examples/navier-stokes}, document version in \url{https://grammaticalframework.github.io/mathlib-informath/examples/navier-stokes/comparison.html}}.

Our informalization includes the definitions and the statements of theorems, leaving out the proofs, because the issue was not about the formal correctness of the proofs but about the adequacy of the statements.
Figure~\ref{fig:lemma86} shows the statement of Lemma 8.6, where a discrepancy had been noticed.

\begin{figure}[tbp]
\begin{claudebox}
\small
\textbf{The original paper} \cite{navier-2026}, Lemma 8.6, p.~95:
\begin{quote}
Let $N=v_{t} \cdot \partial_{y}$ on $\mathbb{T}^{2}$, with $v_{t}$ as in (6.2), and let $F$ be a smooth function of zero Haar mean.
Then $N \varphi=F$ has a unique smooth zero-mean solution $\varphi=N^{-1} F$.
This solution is given by the following Fourier series and satisfies the displayed norm bound for every integer $m \geq 0$:
$$N^{-1} F=\sum_{k \in \mathbb{Z}^{2} \backslash\{0\}} \frac{\widehat{F}(k)}{2 \pi i v_{t} \cdot k} e^{2 \pi i k \cdot y}, \quad\left\|N^{-1} F\right\|_{C_{y}^{m}} \leq C_{m}\|F\|_{C_{y}^{m+4}} . \qquad (8.19)$$
\end{quote}

\textbf{Lean}, \ttt{NavierStokes/SmoothFamilyTorusInverse.lean}, line 865:
\begin{lstlisting}[basicstyle=\ttfamily\footnotesize]
theorem inverse_finiteJets (d : Direction) (n : ℕ) :
    ∃ K : ℝ, 0 ≤ K ∧ ∀ (f : Source P) (S : Set P) (C : ℝ),
      ContDiff ℝ ∞ f → Periodic f → 0 ≤ C →
      JetBound f S (n + 5) C → JetBound (inverse d f) S n (K * C)
\end{lstlisting}

\textbf{Informath}:
\begin{quote}
Let $P$ be a normed additive commutative group such that $P$ is a normed space over $\mathbb{R}$ and $\mathrm{FiniteDimensional}(\mathbb{R}, P)$.
Let $d$ be a direction. Let $n \in \mathbb{N}$.
Then there exists a real number $K$, such that $0 \leq K$ and for all elements $f$ of $(P \times \mathbb{R}^2 \to \mathbb{C})$, for all elements $S$ of $\wp P$, for all real numbers $C$,
if $f \in C^{\infty}$, then if $f$ is periodic, then if $0 \leq C$, then if $\|f\|_{C^{n+5}(S \times \mathbb{R}^2)} \leq C$, then
\[\Big\|\lambda z_{1} .\, \sum_{k} \big(((2\pi i) \times (v_{d} \cdot k))^{-1} \times \widehat{f(\pi_1(z_1), \cdot)}(k) \times e^{2\pi i\, k \cdot \pi_2(z_1)}\big)\Big\|_{C^{n}(S \times \mathbb{R}^2)} \leq K \times C.\]
\end{quote}

\caption{Lemma 8.6 of the Navier--Stokes proof in \cite{navier-2026}, the corresponding Lean theorem discussed in \cite{bastounis-al-2026}, and an informalization of the Lean code.
The informalization uses an additional symbol table of 85 entries written by Claude from the Lean definitions, in the notation of the paper, for instance
\ttt{JetBound : \$\textbackslash|\#1\textbackslash|\_\{C\^{}\{\#3\}(\#2 \textbackslash times \textbackslash mathbb\{R\}\^{}2)\} \textbackslash leq \#4\$}.
It shows that the Lean theorem has $n+5$ where the paper has $m+4$.
For clarity, it also unfolds the definitions of \ttt{inverse}, \ttt{directionalInverse}, \ttt{series}, \ttt{inverseCoeff}, and \ttt{multiplier} in the Dedukti statement ($\delta\beta$-conversion, which preserves its meaning), so that the Fourier series of the paper's equation 8.19 appears in the conclusion.
}
\label{fig:lemma86}
\end{claudebox}
\end{figure}

The Riemann case study refers to the code published by Levent Alpöge at Anthropic on 20 November 2026, using an internal version of Claude\footnote{\url{https://github.com/homeowmorphism/riemann-hypothesis-original}}.
Shorter versions were soon published by the Lean community, and our informalization was based on one of those\footnote{\url{https://github.com/lsernau/grh-lean/tree/72fead1/grh-compact}}.
In this case, the interest was in getting an overview of the proof: its steps in a logical order where nothing is used before it has been proved.
The result thus reads like a ``book'', which states the theorems in such an order.
The proofs are not shown in full, but only the references to earlier theorems that are used in each proof.
The resulting code is available in the mathlib-informath repository\footnote{\url{https://github.com/GrammaticalFramework/mathlib-informath/tree/main/examples/riemann/book}, document version in \url{https://grammaticalframework.github.io/mathlib-informath/examples/riemann/book/index.html}}.
If printed out as a ``book'', the resulting informalization is a PDF document of 2,208 pages\footnote{\url{https://grammaticalframework.github.io/mathlib-informath/examples/riemann/book/grh-book.pdf}}.
Figure~\ref{fig:riemann} shows a few examples from that document.
Table~\ref{tab:riemann} shows some statistics of the project.

The case studies needed around 11 hours (Riemann) and 3 hours (Navier--Stokes) of active Claude Code time (Table~\ref{tab:effort}), running on a MacBook Pro M4, under a Claude Max subscription.
The token limits of the subscription were not even close to being reached.
With Riemann, which was meant to be readable as a whole, several iterations have been made to fix systematic issues in symbol tables.
For example, it turned out that many symbol table entries from Mathlib had been overridden by worse ones extracted from the Riemann proof.
In addition, the logical structure of complex statements was displayed more clearly by using bullet lists, which required a few new grammar rules and corresponding semantic and NLG extensions.

\begin{figure}[tbp]
\begin{claudebox}
\centering
\begin{minipage}{0.96\textwidth}
\small
\textbf{The Riemann hypothesis.} Let $s \in \mathbb{C}$. Assume that
\begin{itemize}\setlength{\itemsep}{0pt}\setlength{\parskip}{0pt}
\item $\zeta(s) = 0$.
\item there exists no natural number $n$, such that $s = -2(n + 1)$.
\item $s \neq 1$.
\end{itemize}
Then $\Re s = \frac{1}{2}$.\\
{\footnotesize\href{https://github.com/lsernau/grh-lean/blob/72fead1/grh-compact/src/Main.lean#L4}{\ttt{src/Main.lean: riemannHypothesis}} $\cdot$ \href{https://grammaticalframework.github.io/mathlib-informath/examples/riemann/book/pages/Main.html#riemannHypothesis}{in the book}}

\medskip
\textbf{The zeros of the zeta function.} Let $s \in \mathbb{C}$. Assume that
\begin{itemize}\setlength{\itemsep}{0pt}\setlength{\parskip}{0pt}
\item $\zeta(s) = 0$.
\item there exists no natural number $n$, such that $s = -2(n + 1)$.
\item $s \neq 1$.
\end{itemize}
Then $\Re s = \frac{1}{2}$.\\
{\footnotesize\href{https://github.com/lsernau/grh-lean/blob/72fead1/grh-compact/src/Main.lean#L6}{\ttt{src/Main.lean: riemannZeta\_eq\_zero\_re}} $\cdot$ \href{https://grammaticalframework.github.io/mathlib-informath/examples/riemann/book/pages/Main.html#riemannZeta_eq_zero_re}{in the book}}

\medskip
\textbf{GRH for Dirichlet L-functions, half-plane form.} Let $N$ be a nonzero natural number. Let $\chi$ be a Dirichlet character modulo $N$. Let $s \in \mathbb{C}$. Assume that
\begin{itemize}\setlength{\itemsep}{0pt}\setlength{\parskip}{0pt}
\item $\frac{1}{2} < \Re s$.
\item either $\chi \neq 1$ or $s \neq 1$.
\end{itemize}
Then $L(\chi, s) \neq 0$.\\
{\footnotesize\href{https://github.com/lsernau/grh-lean/blob/72fead1/grh-compact/src/Main.lean#L8}{\ttt{src/Main.lean: LFunction\_ne\_zero\_of\_half\_lt\_re}} $\cdot$ \href{https://grammaticalframework.github.io/mathlib-informath/examples/riemann/book/pages/Main.html#LFunction_ne_zero_of_half_lt_re}{in the book}}

\medskip
\textbf{GRH for Dirichlet L-functions.} Let $N$ be a nonzero natural number. Let $\chi$ be a Dirichlet character modulo $N$. Let $s \in \mathbb{C}$ such that $0 < \Re s < 1$ and $L(\chi, s) = 0$. Then $\Re s = \frac{1}{2}$.\\
{\footnotesize\href{https://github.com/lsernau/grh-lean/blob/72fead1/grh-compact/src/Main.lean#L10}{\ttt{src/Main.lean: LFunction\_eq\_zero\_re}} $\cdot$ \href{https://grammaticalframework.github.io/mathlib-informath/examples/riemann/book/pages/Main.html#LFunction_eq_zero_re}{in the book}}

\medskip
\textbf{GRH for primitive Dirichlet characters.} Let $N$ be a nonzero natural number. Let $\chi$ be a primitive Dirichlet character modulo $N$. Let $s \in \mathbb{C}$ such that $0 < \Re s < 1$ and $L(\chi, s) = 0$. Then $\Re s = \frac{1}{2}$.\\
{\footnotesize\href{https://github.com/lsernau/grh-lean/blob/72fead1/grh-compact/src/Main.lean#L12}{\ttt{src/Main.lean: LFunction\_eq\_zero\_re\_of\_isPrimitive}} $\cdot$ \href{https://grammaticalframework.github.io/mathlib-informath/examples/riemann/book/pages/Main.html#LFunction_eq_zero_re_of_isPrimitive}{in the book}}
\end{minipage}
\caption{Five declarations of grh-lean as the informalized book shows them.
The book has a section for each of the 794 Lean files, in an order where nothing is used before it is stated; each declaration links to its source on GitHub, and each proof is a line of the lemmas it cites, with links to the project's lemmas.
The Riemann hypothesis only names its proposition, Mathlib's \ttt{RiemannHypothesis}, which the reading unfolds.
}
\label{fig:riemann}
\end{claudebox}
\end{figure}

\begin{table}[tbp]
\begin{claudebox}
\centering\footnotesize
\begin{tabular}{lrr}
\toprule
\multicolumn{3}{l}{\textbf{grh-lean}, compact edition (72fead1)} \\
\midrule
& whole project & informalized \\
\midrule
Lean modules (files) & 794 & 794 \\
Lean code, characters & 7,036,056 & 5,730,076 \\
declarations in the source & 10,937 & 10,872 \\
\quad Dedukti judgements exported & & 11,708 \\
Lean without proofs, characters & 1,666,338 & 1,649,987 \\
concepts defined & 3,156 & 3,156 \\
English readings, characters & & 7,630,272 \\
\bottomrule
\end{tabular}

\caption{The compact edition of grh-lean in numbers. %
The informalized part is everything the five theorems of \ttt{src/Main.lean} depend on, which is almost the whole edition: the declarations of their dependency closure (12,836 constants with the generated ones, such as the fields of structures), counted by the text of the declarations rather than of whole files.
}
\label{tab:riemann}
\end{claudebox}
\end{table}

\section{Other uses of mathlib-informath}
\label{sec:other}

\begin{figure}[tbp]
\includegraphics[width=\textwidth]{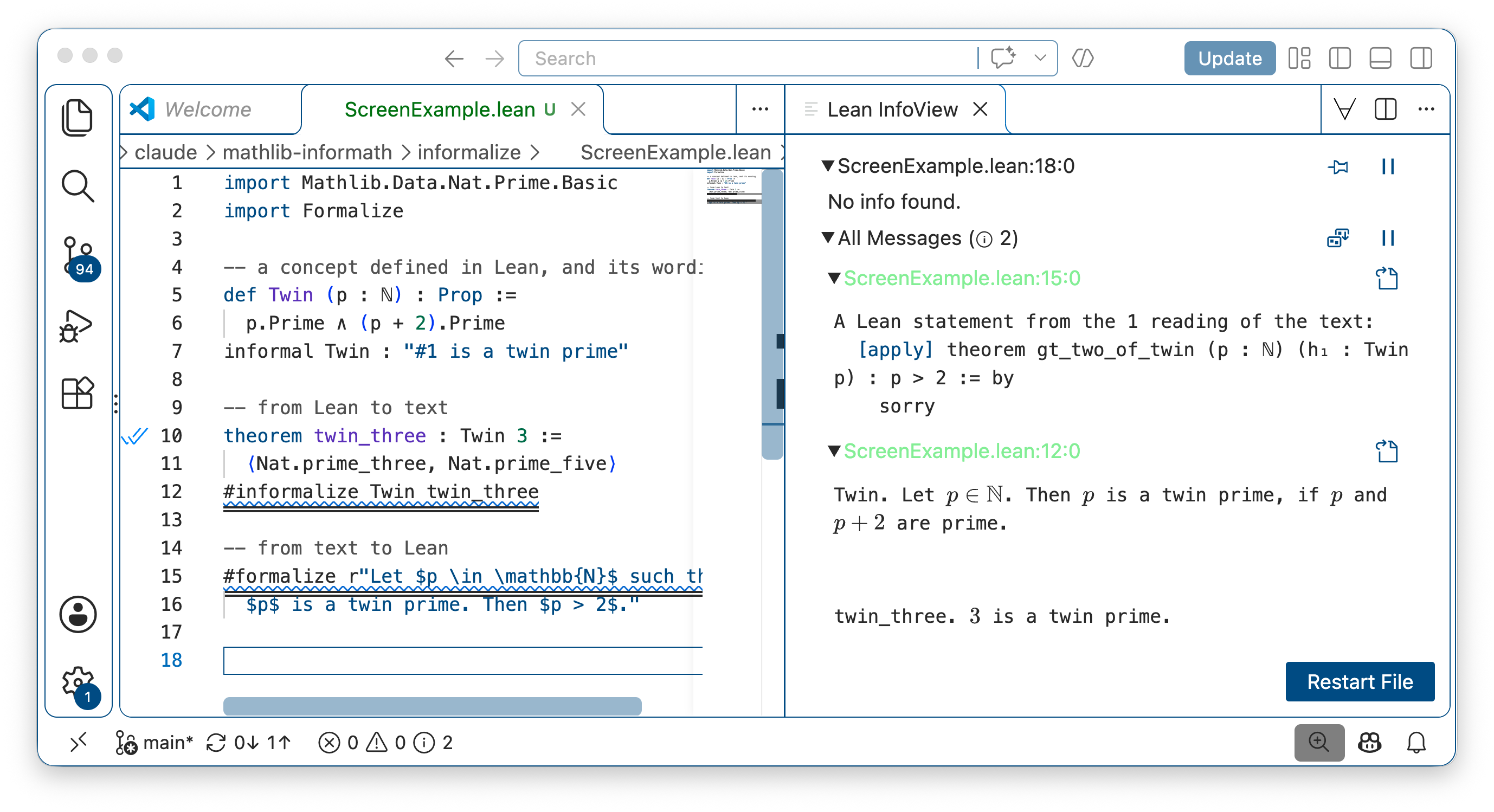}
\caption{Lean in Visual Studio Code with Informath enabled.
}
\label{fig:vscode}
\end{figure}

The informalization via Informath works for any code written in Lean.
Since a common way to program in Lean is via editors such as Visual Studio Code, we have made Informath accessible from them.
This is enabled by three new Lean commands:
\begin{itemize}
\item \verb6#informalize <IDENT>6 prints the type and the definition (including proofs) of a Lean identifier in natural language (any of the ones supported by the grammar).

\item \verb6informal <IDENT> : <ENTRY>6 defines the symbol table entry of the Lean identifier using the same syntax as \texttt{.dkgf} files.

\item \verb6#formalize <STRING>6 converts a natural language judgement to Lean by using Informath's parser. 
\end{itemize}
Figure~\ref{fig:vscode} shows a screen dump from Visual Studio Code with examples of all three commands.

A lexicon defined by Informath's \texttt{.dkgf} files can be used independently in template-based informalization.
An example of this is the Imprimatur system \cite{gordon-2026}\footnote{\url{https://github.com/theorem-press/imprimatur}}, which uses a part of the Mathlib lexicon for this purpose.
A template-based system uses the symbol table entries essentially as context-free rules added on top of a context-free grammar.
This is unlike Informath, where the entries are parsed as grammatical objects and accessed through a GF grammar, enabling uses that are different from the literal templates, such as plural forms; see Section~\ref{sec:informath} above.
Template-based generation can, however, be sufficient for simple rendering of content, at least in English.
The advantage of using Informath-controlled rules even there is that their grammaticality and semantic well-typedness have been checked.

Another system where the symbol table can be reused is Felix (formerly Naproche-ZF) \cite{delon-2024,delon-2026}.
Felix uses a grammar implemented as a set of parser combinators in Haskell, supporting dynamic extensions with new wordings.
With Claude Code, we extracted 1,665 such wordings from the most frequent constants in Mathlib to extend Felix parsing.
Felix was not able to parse most of the Informath-generated Mathlib statements, but the lexicon can be useful when creating content natively in Felix.
In another view, Informath can be seen as an extension of Felix with new syntax rules \cite{delon-ranta-2026}.
The use case for this is to apply NLG to Felix texts to create more variation and enhance readability.

In addition to language processing, Informath's symbol tables can be used for the documentation of mathematics.
An example is Mathlex\footnote{\url{https://github.com/OpenMath/mathlex}}, an experimental multilingual lexicon of mathematical concepts based on the tradition of OpenMath \cite{abbott-al-1996}.
In addition to Lean's Mathlib, Mathlex gives links to other sources such as sTeX \cite{kohlhase-mueller-2022} and Wikidata \cite{vrandecic-kroetzsch-2014}.

\section{Evaluation}
\label{sec:evaluation}

A proper evaluation of the informalization of Mathlib should ultimately test whether the generated texts are faithful renderings of the content.
It should also assess the readability of the results: whether they are easier (for average readers) to understand than Lean code.
Furthermore, it should address the effort in terms of time, money, and --- because an LLM was used --- energy usage and carbon footprint.

No conclusive results are available yet about any of these aspects.
The closest we come is the effort: Table~\ref{tab:effort} was created by Claude to answer some questions that we posed to it.
It is not possible to get accurate figures about energy and carbon.
The ``prorated'' cost in dollars is not the cost we actually paid, since everything fitted in a \$100 monthly subscription.
But it may give an indication of how much the project would have cost at Anthropic's API prices.

\begin{table}[tbp]
\begin{claudebox}
\centering\small\setlength{\tabcolsep}{5pt}
\begin{tabular}{lrrr}
\toprule
& mathlib-informath & Riemann & Navier--Stokes \\
\midrule
dates (UTC, 2026) & Oct 21 -- Dec 19 & Nov 24 -- Dec 19 & Nov 19 -- Dec 16 \\
days with activity & 28 & 8 & 5 \\
subagents & 19 & 1 & 1 \\
active hours, wall-clock & 46.8 & 11.0 & 3.1 \\
active hours, main session & 46.8 & 10.9 & 3.0 \\
agent-hours, subagents & 1.5 & $<0.1$ & $<0.1$ \\
assistant messages & 4,652 & 1,024 & 262 \\
output tokens & 4.0\,M & 0.6\,M & 0.2\,M \\
total tokens & 1,490\,M & 290\,M & 103\,M \\
\quad of which Informath changes for it & 418\,M & 40\,M & 6\,M \\
cost (prorated, see caption) & $\approx$\,\$520 & $\approx$\,\$109 & $\approx$\,\$34 \\
\bottomrule
\end{tabular}
\caption{The Claude effort (Opus 5.5 in Claude Code), measured from the session transcripts.
Riemann includes the book of the grh-lean formalization and the work in the two external checkouts; Navier--Stokes includes \ttt{NavierStokesAndEuler}.
\emph{Active hours} count the gaps of less than 15 minutes between transcript events, including build time and the user's reading time; \emph{wall-clock} counts each hour once, \emph{agent-hours} sum the subagents.
About 99\% of the total tokens are re-reading of cached context; output tokens are a better measure of the work produced.
Creating tables and figures for this paper and proof-reading it took a further 1.5 active hours, 180 messages, and 48\,M tokens ($\approx$\,\$17).}
\label{tab:effort}
\end{claudebox}
\end{table}

The second-easiest aspect to address is the faithfulness of meaning.
Let us look at three aspects that are easy to measure: confidence in the extraction of lexical entries, the amount of ambiguity, and the round-trip property.
The confidence level of each entry is assessed by Claude itself.
Table~\ref{tab:confidence} gives the distribution of entries over three confidence levels, as well as the criteria of classification.
It should be kept in mind that the wordings in languages other than English are mostly direct translations from English and thereby of even lower confidence.

\begin{table}[tbp]
\begin{claudebox}
\centering\footnotesize
\begin{tabular}{@{}lr r@{\ }r r@{\ }r r@{\ }r@{}}
\toprule
level & entries & \multicolumn{2}{c}{uses in statements} & \multicolumn{2}{c}{uses in values} & \multicolumn{2}{c}{all uses} \\
\midrule
high   &    414 & 1,378,435 & (23.9\%) & 1,697,981 & (16.9\%) & 3,076,416 & (19.5\%) \\
medium &  6,053 & 1,055,843 & (18.3\%) & 1,200,676 & (12.0\%) & 2,256,519 & (14.3\%) \\
low    & 23,018 &   505,881 & (8.8\%) &   586,630 & (5.9\%) & 1,092,511 & (6.9\%) \\
\midrule
all    & 29,485 & 2,940,159 & (51.0\%) & 3,485,287 & (34.8\%) & 6,425,446 & (40.7\%) \\
\bottomrule
\end{tabular}
\caption{The lexical entries of mathlib-informath by the confidence of their wording, with the uses of their constants in Mathlib, counted once per declaration, and their share of the uses of all Mathlib constants.
The level is defined in terms of the origin of the wording:
\emph{High}: written one by one for the symbol table (387 entries, 98 of them derived, such as the noun ``monoid'' of the class \ttt{Monoid}), or Informath's own base constants (27).
\emph{Medium}: written by Claude from the docstring and the Lean type (1,981), or extracted by rule from the docstring (4,072).
\emph{Low}: made by rule from the Lean name (23,018), often clumsy, sometimes wrong.
Constants without an entry are rare in statements: of the 5.8\,M uses of constants in Mathlib's statements, 42\% are instances, which the export leaves out, and 289,000 (5.0\%) are uses of constants with no entry in any table, which the text shows as raw Lean names.}
\label{tab:confidence}
\end{claudebox}
\end{table}

\begin{figure}[tbp]
\centering
\includegraphics[width=0.98\textwidth]{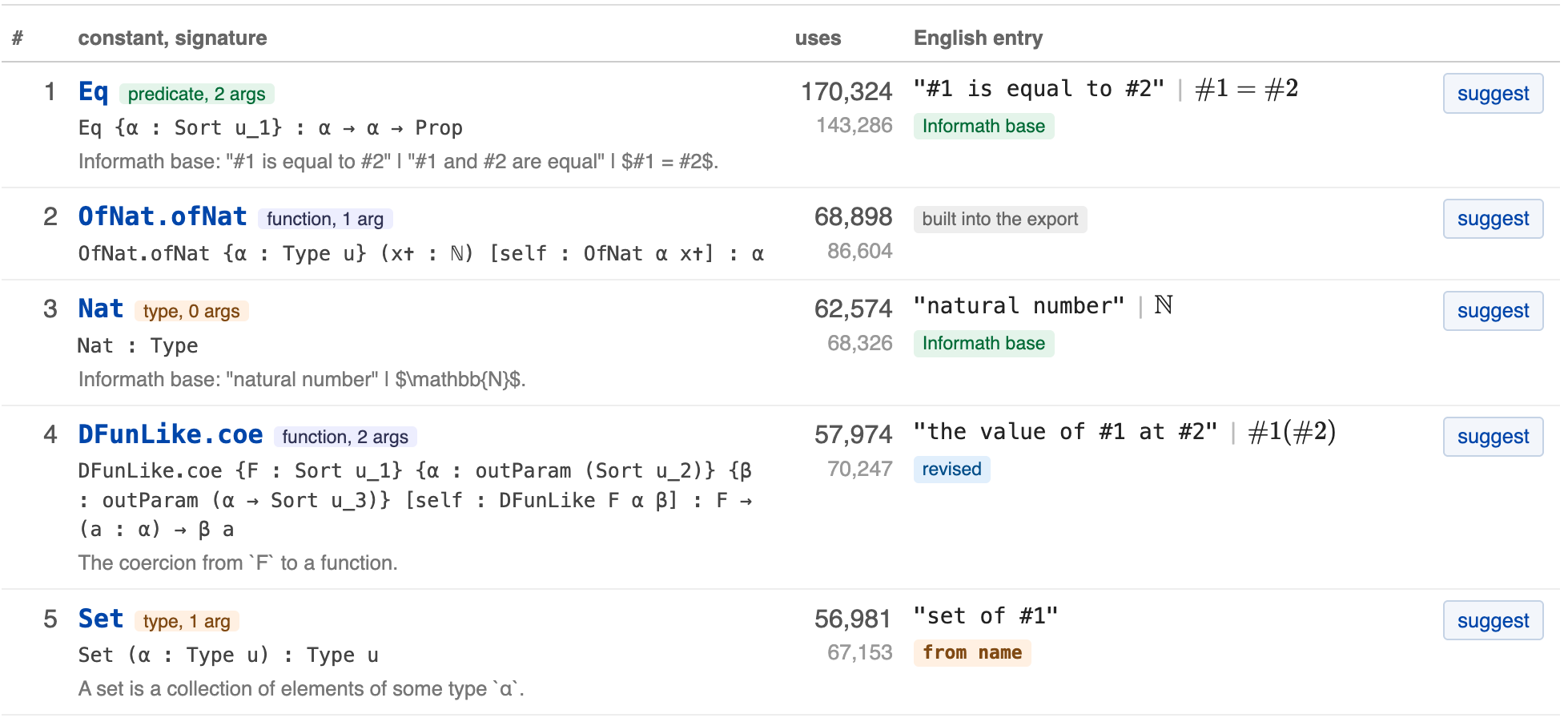}
\caption{The first five symbol table entries in mathlib-informath ordered by descending frequency and equipped with a possibility to suggest changes.
}
\label{fig:synopsis}
\end{figure}

The ultimate test of the symbol table is human judgement, with the possibility to change the wording.
To this end, a synoptic view of it is provided on a GitHub page, with a possibility to suggest changes\footnote{\url{https://grammaticalframework.github.io/mathlib-informath/synopsis.html}}.
The entries are shown in the order of frequency, to maximize the effect of changes.
Figure~\ref{fig:synopsis} shows the beginning of the table.

Table~\ref{tab:overloading} shows the degree to which the symbol table entries are \textbf{overloaded}, that is, used for different Lean constants.
Overloading is a major source of \textbf{ambiguity} in the language of mathematics, as noticed in \cite{ganesalingam-2013}.
In a strongly typed system like Lean, it is typically resolved by type checking.
For the time being, however, we have no evidence of whether this is always possible for the constants in the Mathlib symbol tables of Informath.

\begin{table}[tbp]
\begin{claudebox}
\centering\footnotesize
\begin{tabular}{lr}
\toprule
constants with an entry & 29,469 \\
distinct components of the entries & 15,417 \\
overloaded components & 3,602 (23\%) \\
\quad of which wordings / formulas & 3,498 / 104 \\
constants that share a component with another & 18,091 (61\%) \\
constants of one component: maximum / average of the overloaded & 317 / 5.1 \\
\bottomrule
\end{tabular}

\vspace{2mm}
{\setlength{\tabcolsep}{4pt}\begin{tabular}{rlrl}
\toprule
& component & constants & for example \\
\midrule
1 & \ttt{"the composition of \#1 and \#2"} & 317 & \ttt{AddHom.comp}, \ttt{AlgHom.comp}, \ttt{Path.trans} \\
2 & \ttt{"the lift of \#1 and \#2"} & 229 & \ttt{Con.lift}, \ttt{Padic.lift}, \ttt{Trunc.lift} \\
3 & \ttt{"the image of \#1 under \#2"} & 224 & \ttt{PMF.map}, \ttt{Stream'.map}, \ttt{LieIdeal.map} \\
4 & \ttt{"the map of \#1 and \#2"} & 209 & \ttt{Pi.map}, \ttt{Path.map}, \ttt{ENat.map} \\
5 & \ttt{"the homomorphism of \#1"} & 183 & \ttt{LE.le.hom}, \ttt{Frm.Hom.hom}, \ttt{Lat.Hom.hom} \\
6 & \ttt{"the product of \#1 and \#2"} & 173 & \ttt{Num.mul}, \ttt{Con.prod}, \ttt{Path.mul} \\
7 & \ttt{"homomorphism of \#1 and \#2"} & 168 & \ttt{Rep.Hom}, \ttt{Bimod.Hom}, \ttt{Action.Hom} \\
8 & \ttt{"the opposite of \#1"} & 157 & \ttt{Set.op}, \ttt{SSet.op}, \ttt{Set.unop} \\
9 & \ttt{"the isomorphism of \#1 and \#2"} & 150 & \ttt{Action.mkIso}, \ttt{ModuleCat.isoMk} \\
10 & \ttt{"the inverse of \#1"} & 130 & \ttt{Inv.inv}, \ttt{EReal.inv}, \ttt{Path.symm} \\
\bottomrule
\end{tabular}}
\caption{Overloading in the Mathlib symbol table and the ten most overloaded components.
A \textit{component} of an entry is one of its alternatives separated by \ttt{|}.
A component is \textit{overloaded} if the entries of more than one constant contain it.
The top ten are almost all wordings generated from Lean names, where a last name component such as \ttt{map} is shared by many namespaces.
}
\label{tab:overloading}
\end{claudebox}
\end{table}

As our final metric of semantic faithfulness, the \textbf{round-trip test} compares MathCore trees with their NLG variants.
The test can fail if the NLG or the semantic rules are incorrect. 
A variant is \textbf{exact} if the original tree is among its semantic values.
The results are given in Table~\ref{tab:roundtrip}.
Since the exact match condition is too strict, the table defines a more relaxed metric based on equating some variants, as a kind of \textbf{intensional equality}.
The criteria used are much stricter than logical equivalence, even intuitionistically.
They are even stricter than definitional equality: $2 + 2$ and $2 \times 2$ are not treated as intensionally equal.
The general issue addressed by these criteria is the correctness of a formalization with respect to a gold standard.
This issue also arises when evaluating the results of autoformalization, as in \cite{jiang-al-2024,huang-al-2025}.
The criteria used here are followed by the NLG rules of Informath, and they could be seen as a proposal open to a more general discussion.

\begin{table}[tbp]
\begin{claudebox}

The most important equalities applied when assessing round trips:
\begin{itemize}
\item \textbf{Splitting and order of hypotheses.} Hypotheses are split into one variable or one proposition each (``let $a, b \in G$ such that $A$ and $B$'' is four hypotheses) and sorted.
\item \textbf{Bracketing of connectives.} Conjunctions and disjunctions are flat lists: $A \wedge (B \wedge C)$, $(A \wedge B) \wedge C$, and ``$A$, $B$ and $C$'' are equal.
\item \textbf{Currying of antecedents.} ``If $A$, then if $B$, then $C$'' is ``if $A$ and $B$, then $C$''.
\item \textbf{Quantifiers.} The universal quantifier distributes over conjunction: $\forall x\,(A \wedge B)$ is $\forall x\,A \wedge \forall x\,B$, and the conjunctions this creates are flattened again. A negated existential is equal to a universal of a negation: $\neg\exists x\,A$ is $\forall x\,\neg A$.
\item \textbf{Variables of the conclusion as hypotheses.} Universal quantifiers and antecedents of a theorem's conclusion are equal to hypotheses: ``for all $n \in \mathbb{N}$, if $n$ is even, then $n+1$ is odd'' is ``let $n \in \mathbb{N}$ such that $n$ is even; then $n+1$ is odd''.
\item \textbf{Structure clauses.} The fields of a structure are split into one proposition each, and its data fields are put before its properties, whereas Lean may interleave data and properties.
\item \textbf{Variable names.} The variables declared by hypotheses are renamed in the order of their first occurrence in the conclusion, so that a variable that NLG has dropped (``every element is \ldots'') matches the original. Bound variables are renamed in the order of their binders.
\end{itemize}

\centering\footnotesize
\begin{tabular}{lrr}
\toprule
& statements & definitions \\
\midrule
judgements & 9,080 & 41,247 \\
given up (time limit) & 4 & 108 \\
\midrule
NLG variants & 529,982 & 343,385 \\
\quad exact & 11,540 & 63,883 \\
\quad same hypotheses & 253,438 & 272,080 \\
\quad equivalent & 264,956 & 7,018 \\
\quad lost & 48 & 404 \\
\quad judgements with a lost variant & 6 & 35 \\
\midrule
default output & 24,651 & 39,724 \\
\quad lost & 8 & 11 \\
\quad judgements with a lost default output & 5 & 5 \\
\bottomrule
\end{tabular}
\caption{The round trip of NLG and semantics over the statements of the 82 modules and all definitions of Mathlib, as shown in Table~\ref{tab:mathlib}.
Judgements are counted once: a declaration listed in two modules of Table~\ref{tab:mathlib} counts once, and a class counts twice, both as a structure and as a predicate.
The 404 lost variants of definitions, in 35 judgements, are mostly classes whose predicate the semantics reads back as a composite statement (e.g.\ \textit{cofiltered or empty}, 185 variants), a class read back as a noun (100 variants of 6 judgements), and structures whose variables are renamed differently (58 variants of 5 judgements).
The 48 lost variants of statements are in 6 judgements, about half of them an adjective read back with another number of arguments (\ttt{ZMod.val\_ofNat}).}
\label{tab:roundtrip}
\end{claudebox}
\end{table}

\FloatBarrier
\section{Conclusion}
\label{sec:conclusion}

In this paper, we have reported on symbolic informalization, that is, rule-based translation, of Lean's Mathlib to the ordinary language of mathematics. 
The translation is driven by the system Informath, which is based on a grammar that generates informal expressions for logical propositions, definitions, and proofs.
To make the output completely natural, the grammar is complemented with a translation lexicon that maps formal constants to verbal expressions with nouns, adjectives, and verbs, as well as conventional \LaTeX\ symbols.
The lexicon covers 29,193 (71\%) of Mathlib's 40,959 constants and 90\% of their occurrences in the parts of Mathlib addressed: the theorems and proofs of 82 modules and all non-theorem definitions.
In addition to these parts, there is a stand-alone program applicable to arbitrary Lean code.
It can produce translations not only in English but also in a growing number of languages, including Czech, French, and German.
The grammar and the lexicon can also be used in combination with other systems such as Imprimatur, Felix/Naproche, Verbose Lean, and sTeX.

The main goal of symbolic informalization is to make formal code readable for humans without losing the reliability provided by formal proof checkers.
The main challenge in scaling it up to Mathlib is the size of the lexicon.
To help with this, we used Claude Code (model Opus 5.5) to extract the lexicon from Mathlib's docstrings and identifier names, matched with Informath's base vocabulary of mathematics.
The result is a set of rules similar to symbol tables used in compilers.
The translation itself is thereby completely rule-based, allowing an exact alignment of formal code with its informalization.

The grammatical correctness and semantic well-typedness of the lexicon have been checked continuously by Informath as a part of the feedback loop to Claude.
Some other correctness aspects have also been evaluated by automated methods: the confidence level of each lexical entry, the degree of ambiguity resulting from overloading, and the round-trip property of natural language generation and semantics. 
The ultimate assessment still needs human judgement, which is facilitated by a public web page where users can suggest corrections.

The basic Informath system is the result of many years of research and manual engineering work.
This paper shows an experiment in scaling it up with the help of agentic coding.
Mathlib itself is as comprehensive a test case as one can wish. 
A further stress test was provided by the proofs of Navier--Stokes and Riemann, which were reported in the media during the process of writing this paper.
Claude Code was used in adapting Informath to the published code, but it was always instructed to produce explainable and reusable symbolic rules and not the final output.

The project has created open-source tools and resources that are free for the community to deploy, test, and improve.
We feel that the main hypothesis behind this work has already been supported: symbolic informalization is a feasible method that can make formal mathematics human-readable and thereby help to understand it, in particular when assessing autoformalizations produced by AI systems.

\subsection*{Acknowledgements}

My thanks go first to Josef Urban, who introduced me to agentic coding and gave valuable feedback throughout the project.
Philippe de Groote and Paul-André Melliès gave some important ideas for the informalization of proofs, and Jan von Plato and Amélie Ledein helped me to work out the final algorithms.
Emily Riehl pointed out some unexpected properties of Mathlib.
Andy Gordon adopted the Informath lexicon in his Imprimatur project and made many improvements.
This work has been supported by the European Research Council through the grants \textit{NextReason} (Grant ID 101200949) and \textit{MALINCA} (Grant ID 101167526).

\clearpage
\bibliographystyle{plain}
\bibliography{gf-bib}

\end{document}